\documentclass[conference]{IEEEtran}

\usepackage[T1]{fontenc}
\usepackage[utf8]{inputenc}
\usepackage{microtype}
\usepackage{graphicx}
\usepackage{booktabs}
\usepackage{xcolor}
\usepackage{cite}
\usepackage[hidelinks]{hyperref}

\graphicspath{{figures/}}

\newif\iffinal
\finaltrue
\iffinal
  
\else
  
\fi

\title{Bounded AI Agents for Small Security Teams:\\An Open-Source Agentic SOC on a Basic SIEM}

\author{%
  \IEEEauthorblockN{Edwin Kairu}
  \IEEEauthorblockA{Carnegie Mellon University Africa\\
    Kigali, Rwanda\\
    ekairu@cmu.edu}
  \and
  \IEEEauthorblockN{Noah Shumba}
  \IEEEauthorblockA{Carnegie Mellon University Africa\\
    Kigali, Rwanda\\
    nshumba@andrew.cmu.edu}
}

\begin{document}
\maketitle

\begin{abstract}
Security teams protecting Digital Public Infrastructure in resource-constrained regions, such as much of sub-Saharan Africa, face far more SIEM alerts than they can read, with few analysts and little budget for commercial AI products. We present an open-source agentic security operations system built for that setting and running on the free (Basic) license of the Elastic Stack. A triage agent groups new alerts by host every hour, asks a language model for a verdict, and closes routine alerts with a label that keeps them reviewable. An investigation agent takes the hosts judged malicious or inconclusive, runs its own read-only queries through a fixed set of typed tools, and opens a case whose statements cite the queries behind them. When the SIEM cannot answer a question, a fleet of security nodes carries the case to the host itself: each node polls the orchestrator over mutual TLS, runs a bounded, read-only investigation loop with no shell, and posts its finding back to the case. Analysts read, question and steer the system from a web assistant under their own SIEM permissions. They can also contain a host or reverse an attacker's changes, through a separate service that accepts only single-use approvals and that no model can reach. We report a two-week pilot on two deployments in one academic SOC: 3{,}132 triage reports and 585 investigations with four hosted models. The share of investigations left inconclusive, which analysts must review, ranged from 9\% to 76\% across models and periods, and on the same hosts it fell from 74\% to 10\% between model families. During an authorized penetration test, the system opened a case for both hosts on which the tester gained root access, and a security node reported the exact privileged commands. We also describe failure modes that we believe generalize to agentic security deployments. The accuracy of the verdicts has not yet been measured.
\end{abstract}


\section{Introduction}
\label{sec:intro}

Security Operations Centers ingest telemetry from endpoint agents, network sensors and integrations, and analysts must decide which of the resulting alerts deserve attention. Practitioners report that most alerts are false positives or benign triggers that still need manual validation~\cite{alahmadi2022}. The gap is widest for small teams. In much of Africa, building the cybersecurity workforce is itself still under way~\cite{tshekiso2025}, and a national identity, payment or health platform may be defended by a handful of people, without a commercial SOC platform or the budget to send data to a hosted AI service.

Language-model agents can perform useful triage, evidence gathering and reporting when given tools and memory~\cite{agentsoc,cortex,policyhunt}. Published systems, however, are mostly designed for large enterprises~\cite{agentsoc,cortex} and evaluated on datasets and benchmarks rather than in operation~\cite{policyhunt,sia,cybersoceval}. For a small team, the questions are different. Can an agent take the first pass through the queue without hiding anything? Can it reach the host when the SIEM is not enough, without becoming a new attack path? Can analysts stay in charge without becoming the bottleneck again?

This paper presents a system designed around those questions. Its contributions are:

\begin{enumerate}
\item \textbf{A two-stage triage and investigation pipeline} over a free SIEM license. Alerts are judged per host, routine ones are closed reviewably, and suspicious hosts receive a multi-step, read-only investigation whose report cites the evidence behind each statement (Section~\ref{sec:pipeline}).
\item \textbf{A host-level investigation fleet} in which nodes poll for work, never accept inbound connections, and investigate through a closed set of typed, read-only tools under hard limits. Cases reach a node by its machine identity rather than its name or address, and findings flow back to the originating case (Section~\ref{sec:fleet}).
\item \textbf{An enrollment protocol} that needs only the orchestrator's address and a shared secret, which authenticates both ends without being transmitted, and delivers every credential a node needs (Section~\ref{sec:enroll}).
\item \textbf{Separation of investigation from action}: an analyst with a dedicated role requests a remediation, a service with no network access mints a single-use approval bound to the exact action, and a separate executor on the host checks it again, protects critical objects and records the prior state so that most actions can be undone. New installations are dry-run (Section~\ref{sec:remediation}).
\item \textbf{Human authority without human bottlenecks}: an analyst-facing assistant that works under each analyst's own SIEM permissions, a feedback loop in which scoped analyst notes, including those proposed from closed cases, outrank earlier model verdicts, and a deployment context that describes the SOC's own software to every agent (Sections~\ref{sec:pipeline} and~\ref{sec:assistant}).
\item \textbf{Operational findings} from a two-deployment pilot with four language models and authorized penetration tests: agents flag authorized changes they cannot see, feedback and thresholds silently suppress work, evidence checks discard valid evidence, and the choice of model decides how much work returns to analysts (Sections~\ref{sec:eval} and~\ref{sec:findings}).
\end{enumerate}

The system is open source under the MIT license at \url{https://github.com/cylab-africa/agentic-soc-fleet}. This paper describes release v0.3.3.

\section{Related Work}
\label{sec:related}

\paragraph{Surveys} Vinay~\cite{vinay2025} traces agentic AI in cybersecurity through five generations, from text-only reasoners to constrained-autonomy pipelines, and names response validation, tool-use correctness and safeguards for high-impact actions as open problems. Lazer et al.~\cite{lazer2026} survey defensive and offensive uses and the governance gaps they expose, including oversight evasion and memory poisoning. Our design addresses several of these problems with mechanisms outside the model.

\paragraph{Defensive SOC agents} CORTEX~\cite{cortex} uses role-specialized agents that gather evidence and produce auditable triage decisions, and releases a dataset of SOC investigations. AgentSOC~\cite{agentsoc} combines perception, anticipatory reasoning and risk-based action planning, evaluated conceptually with a small proof of concept. Sahay et al.~\cite{policyhunt} combine anomaly detection, reinforcement learning and a language model over a commercial SIEM, evaluated on benchmark and simulated data. Our system differs in three ways: it runs entirely on a free SIEM license with a local model by default, it extends investigation onto the monitored hosts, and it confines every agent to typed read-only tools, leaving every change to a host outside the model.

\paragraph{LLMs in live SOCs and benchmarks} Singh et al.~\cite{singh2025} studied ten months of analyst queries in a live SOC. They found that analysts use language models to interpret evidence rather than to decide, and recommend surfacing evidence over recommendations. Our query-cited reports follow that recommendation. Benchmarks such as SIABENCH~\cite{sia} and CyberSOCEval~\cite{cybersoceval} measure model capability in controlled settings, which complements the operational view we report.

\paragraph{Governed execution and tool safety} Jing~\cite{governed} argues that the path from a model's candidate action to its privileged effect must be governed outside the model, with structured intents and one-shot approvals bound to what will run. Shaikh and Montaruli~\cite{toolpoison} measure tool poisoning over the Model Context Protocol across twelve agent frameworks and find no intentional defense in any of them. Our remediation design follows the first result. Our closed, locally defined tool sets and our treatment of all tool output as untrusted data respond to the second.

\paragraph{Commercial platforms} Vendors have introduced agentic features into commercial SOC products~\cite{google2025,omdia2025}. These systems are closed and typically require paid licenses, so we cite them as context rather than as comparators.

\section{Setting and Requirements}
\label{sec:setting}

The system was built in the Upanzi Network at Carnegie Mellon University Africa, whose academic SOC monitors lab and partner infrastructure with the Elastic Stack. We derived five requirements from that setting:

\begin{enumerate}\renewcommand{\labelenumi}{R\arabic{enumi}}
\item \textbf{No new license cost.} Use only free-license SIEM features, and run the model locally by default.
\item \textbf{Nothing hidden.} Every alert the system closes stays visible and reopenable, and only humans close cases.
\item \textbf{Evidence over assertion.} Every claim in a report must point to the query that supports it.
\item \textbf{No new attack surface.} No inbound ports on monitored hosts, no shell for any investigating model, and no stored analyst or host passwords.
\item \textbf{Simple to deploy.} One installer per role and operating system, with few questions.
\end{enumerate}

\section{System Overview}
\label{sec:overview}

\begin{figure*}[t]
  \centering
  \includegraphics[width=0.85\textwidth]{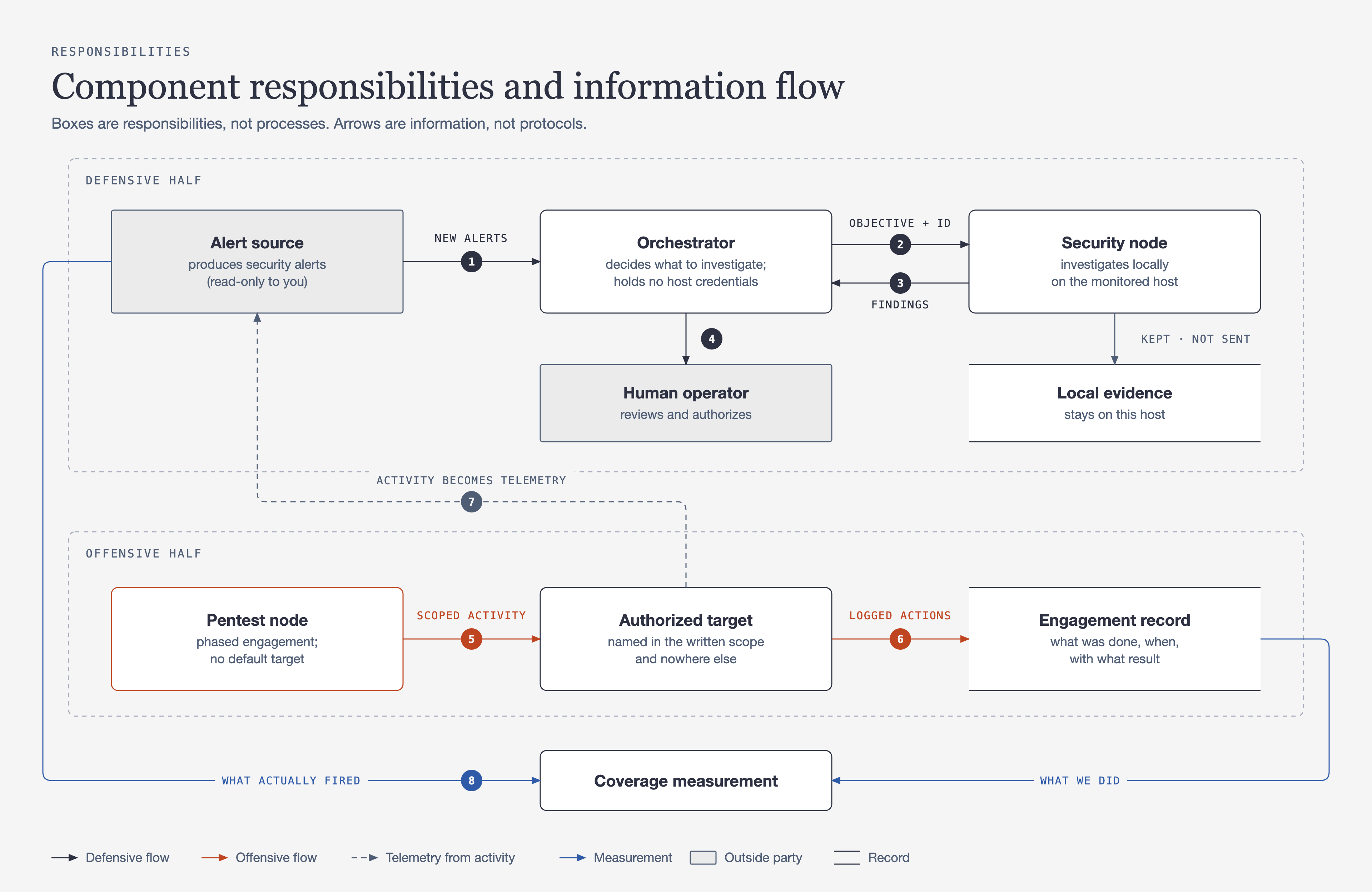}
  \caption{Component responsibilities and information flow. Defensive half: the orchestrator reads new alerts (1), sends an objective to the security node (2), receives findings (3), and a human operator reviews and authorizes (4). Offensive half: the pentest agent runs scoped activity against an authorized target (5) and logs it in the engagement record (6). The activity becomes telemetry in the alert source (7), and what fired is compared with what was done (8). Boxes are responsibilities, arrows are information, and numbers show sequence, not protocol steps.}
  \label{fig:resp}
\end{figure*}

Figure~\ref{fig:resp} shows what each part is responsible for. On the defensive side, the orchestrator decides what to investigate and holds no login credentials for any host. A security node investigates on the monitored host, and the evidence it collects stays there, so that only its findings travel. An analyst reviews and authorizes. The offensive side is a measurement instrument rather than part of the defense: a pentest agent acts only against targets named in a written scope and records every action. Its activity becomes telemetry in the SIEM, and comparing the engagement record with the detections that fired measures detection coverage directly, without waiting for an adversary to reveal the gaps.

\begin{figure*}[t]
  \centering
  \includegraphics[width=\textwidth]{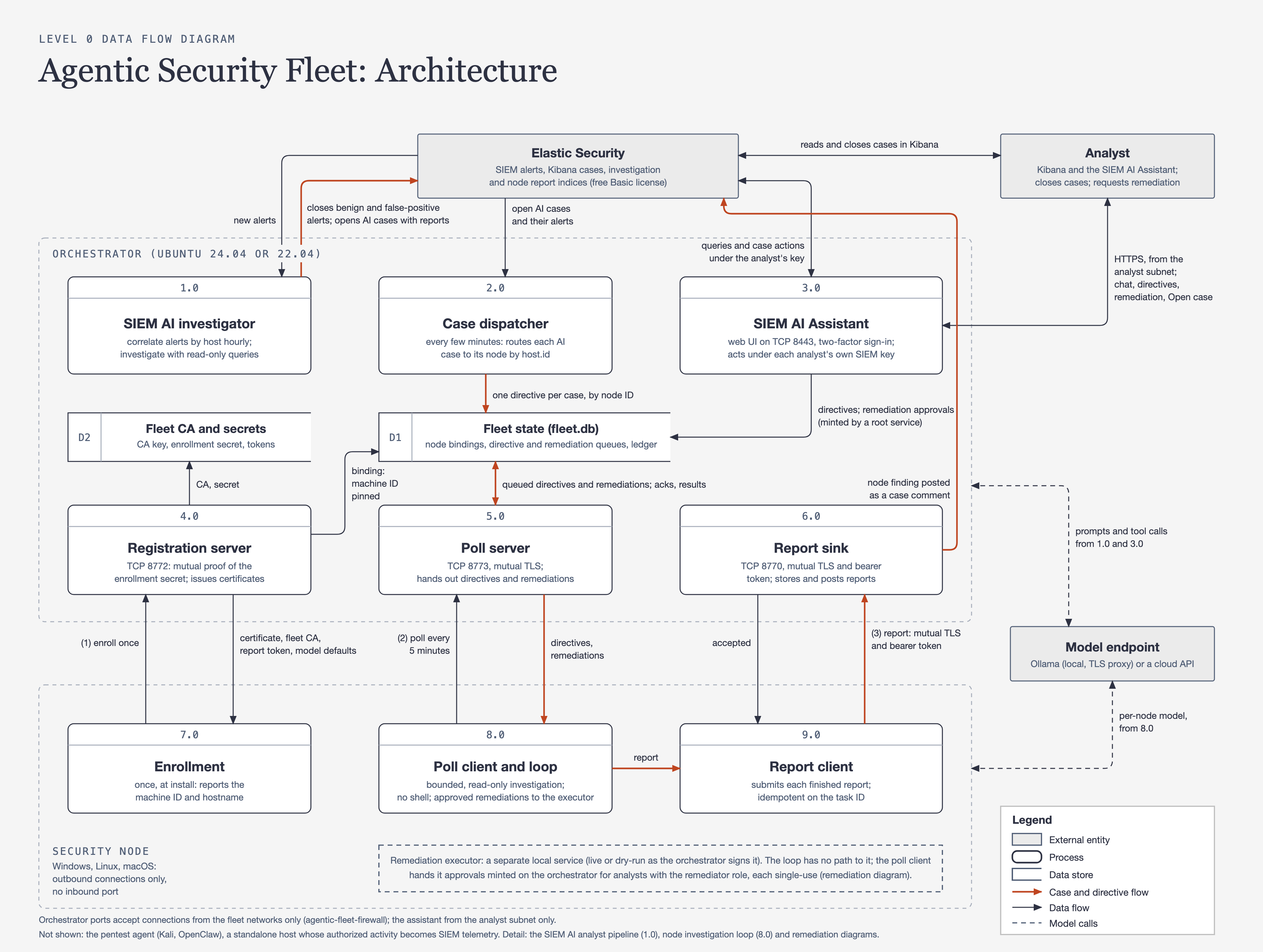}
  \caption{Architecture, level-0 data flow. On the orchestrator, the investigator (1.0) triages alerts and opens cases. The dispatcher (2.0) routes each case to its node by machine identifier through the fleet state (D1). The web assistant (3.0) acts under each analyst's own SIEM key. Registration (4.0), polling (5.0) and the report sink (6.0) face the nodes. A node connects outbound only: it enrolls once (7.0), polls and investigates (8.0), and reports (9.0). The sink posts the finding to the case. Remediation is shown separately (Figure~\ref{fig:remediation}).}
  \label{fig:arch}
\end{figure*}

\begin{figure*}[t]
  \centering
  \includegraphics[width=\textwidth]{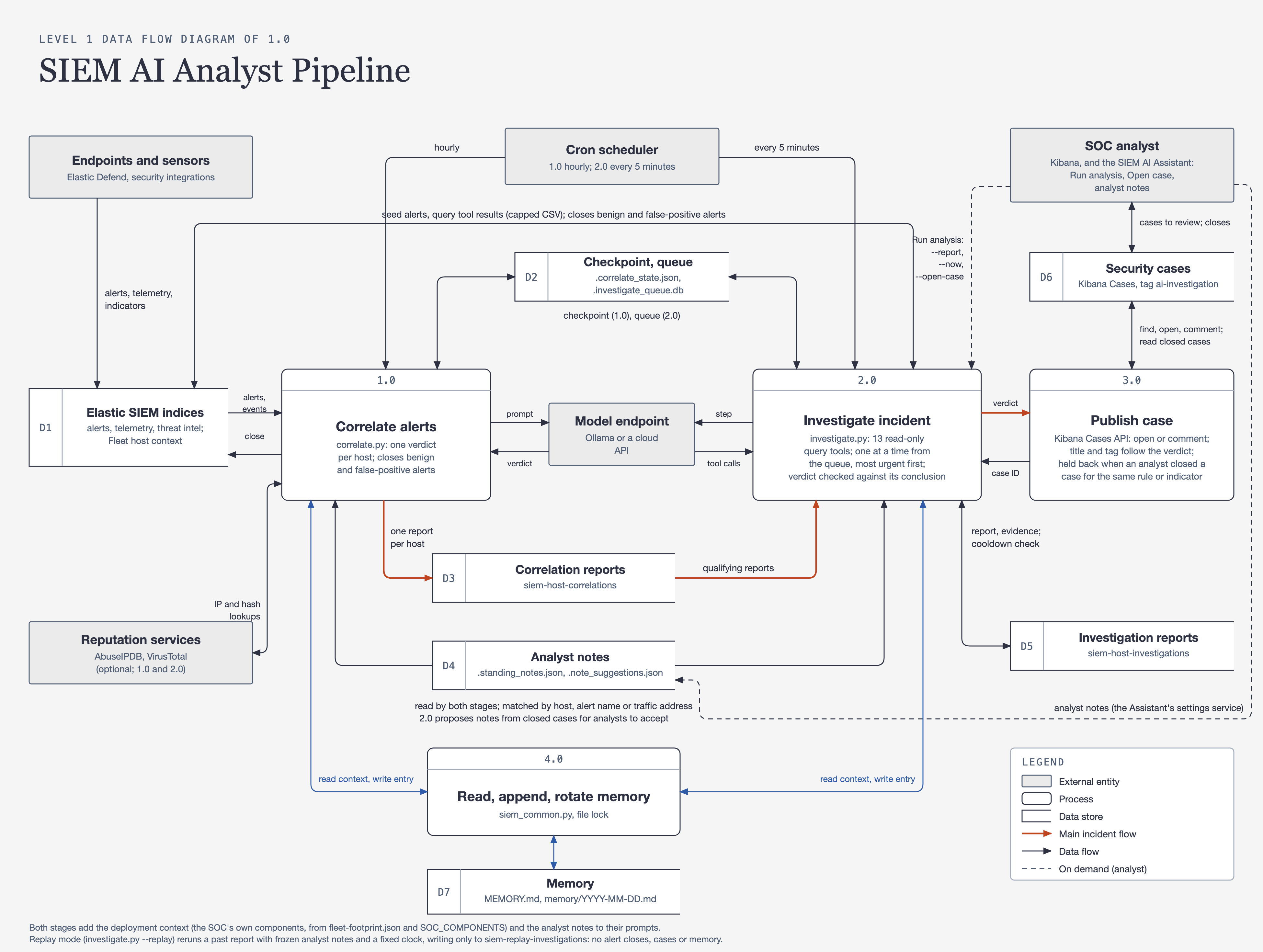}
  \caption{Triage and investigation pipeline, level-1 data flow. Triage (1.0) and investigation (2.0) read the SIEM, consult the model and a shared memory (4.0), and publish cases (3.0) for the analyst.}
  \label{fig:pipeline}
\end{figure*}

\begin{figure*}[t]
  \centering
  \includegraphics[width=\textwidth]{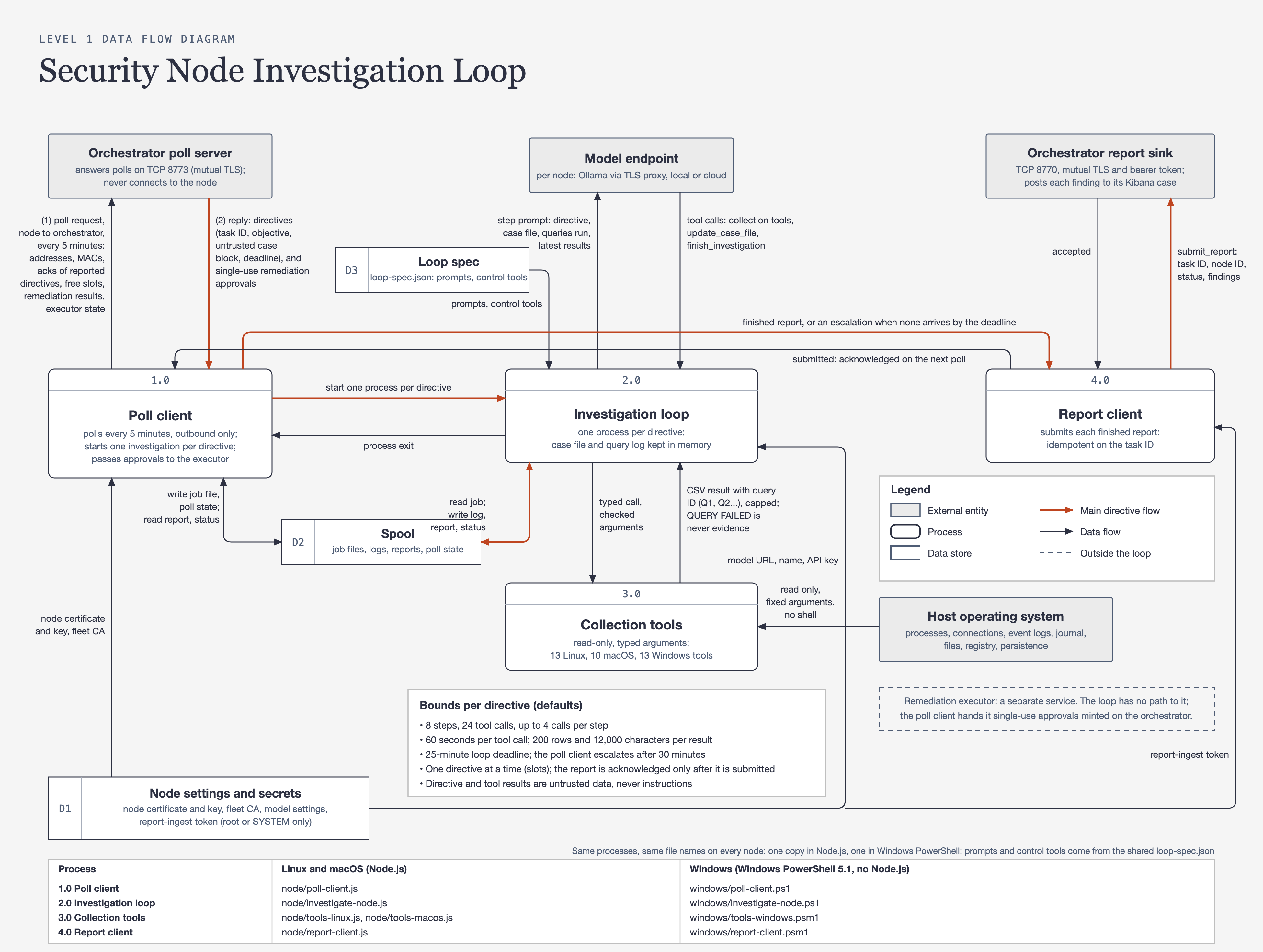}
  \caption{Security node investigation loop, level-1 data flow. The poll client (1.0) polls the orchestrator and starts one investigation loop (2.0) per directive. The loop consults the model and runs read-only collection tools (3.0), and the report client (4.0) submits the report. The processes have the same names in both runtimes.}
  \label{fig:node}
\end{figure*}

The defensive system has three parts (Figure~\ref{fig:arch}): an orchestrator that runs the triage and investigation agents next to the SIEM (Figure~\ref{fig:pipeline}), an analyst-facing web assistant on the same host, and an optional fleet of security nodes on monitored hosts (Figure~\ref{fig:node}). The orchestrator installer offers two options: the AI investigator alone, or the investigator plus fleet dispatch. The pentest agent is a standalone host that does not enroll with the orchestrator.

\section{Triage and Investigation}
\label{sec:pipeline}

\paragraph{Triage} Every hour, the triage agent pulls the alerts raised since its checkpoint, including alerts from third-party integrations such as network intrusion detection, and groups them by host. For each host it gathers linked endpoint and authentication events, threat-intelligence matches already in the SIEM, the host's business context from the endpoint-management service (criticality, environment, role and owner tags), and the analyst notes that match the host, its addresses or its alerts. A model returns a verdict (malicious, benign, false positive or inconclusive), a confidence, a summary and the ATT\&CK tactics involved. Alerts judged benign or false positive are closed with a label, so analysts can review and reopen them (R2). Operators can declare known-noise alert names, which are dropped before triage.

\paragraph{Investigation} Reports judged malicious at a configured confidence, or inconclusive at any confidence, enter a persistent investigation queue, and a single worker takes them most urgent first. Priority comes from an analyst's request, then the verdict and confidence, the alerts' severity and the host's criticality, and rises with time waited so that nothing starves. A host has at most one waiting entry: a new report for that host joins it, so one investigation covers both, rather than being skipped by the per-host cooldown. Each investigation step is stateless: the prompt carries the seed report, a case file the model maintains between steps, an index of the queries already run, and the latest results. The model chooses among thirteen typed, read-only query tools (process trees, process and network activity, authentication events, persistence locations, indicator sweeps across all monitored hosts and, when configured, indicator reputation). The loop runs each call, records the result under a query identifier (Q1, Q2, \ldots), and enforces limits on steps (default 25), tool calls (60), tokens (300{,}000), time (30\,min) and result size. The final report answers fixed questions (initial access, execution, persistence, privilege, lateral movement, command and control, collection, scope), and every statement cites query identifiers. Citations to queries that failed or never ran are removed and flagged (R3). A second check compares the verdict field with the report's written conclusion. When they disagree, the conclusion prevails, except that it can never turn a verdict into one that closes alerts. The agent then opens or updates a case, attaches the alerts, and records the investigation in the SIEM.

\paragraph{Memory and analyst feedback} Both stages read a shared daily memory of recent verdicts. Analysts record what the agents should know as \emph{analyst notes}: a text with a structured scope (hosts, address ranges of the hosts, outside addresses seen in their traffic, alert names and an optional end date) that lasts until it is removed or ends. A model is given only the notes whose scope matches the host and its alerts, plus notes for all hosts, up to a fixed number per report, so the notes can grow without growing every prompt. Each report records which notes it was given and which its verdict rests on. When an analyst closes an AI case with a comment, a model proposes a note from it with the scope filled in, and a model also suggests merging similar notes. Nothing takes effect until an analyst accepts it, a merge that would cover more than the notes it replaces is refused, and replaced notes are kept. Notes outrank earlier model verdicts but not new evidence they do not cover, and the absence of a note is never treated as evidence. For a few days after a closure, a scheduled investigation that repeats the closed case, sharing a detection rule or a verified indicator with it, opens a new case only for a likely or confirmed malicious verdict. Other activity on the host, and any run an analyst requested, opens cases as usual. A held-back report says so and names the closed case.

\paragraph{Deployment context} Every agent is told which of the SOC's own components to expect: the orchestrator, the SIEM back end, the model endpoint, the assistant, the enrolled nodes and what the fleet's installers create on each operating system. The context is computed at the start of each run from installation, upgrade and enrollment records, so it needs no maintenance and cannot go stale. When the host being judged is a component, the model is told so, and its rules keep path, time, account and command line in play, so fleet-named items on a host that never enrolled remain suspicious.

\paragraph{Data sent to the model} Prompts carry host names, user names, addresses and command lines. With a local model, none of this leaves the network. With a hosted model, it reaches the provider as it is, so choosing a provider, and the contract terms that cover it, is also a data protection decision.

\section{The Security Node Fleet}
\label{sec:fleet}

Some questions cannot be answered from SIEM data: whether a persistence entry is still present, what a running process holds open, what a local log contains beyond the forwarded fields. The fleet carries such questions to the host.

\paragraph{Dispatch} A case dispatcher on the orchestrator queues the alerts of open AI cases to the case's node. Host names and addresses are poor identifiers: administrators rename hosts and DHCP reassigns addresses. Each node therefore reports its operating system's machine identifier at enrollment, the same value the SIEM's endpoint agent attaches to every event, and the orchestrator pins it. The dispatcher matches the alerts' host identifier to exactly one node, falls back to every name the node has had when alerts carry no identifier, and refuses a name match when the identifier belongs to another machine. A case that matches no node, or more than one (for example cloned machine images), is logged and not dispatched. Analysts can also send a directive to a node, by its identifier, from the assistant. Every directive is recorded in a tamper-evident, hash-chained ledger and expires if not fetched.

\paragraph{Polling, not pushing} Nodes never accept connections (R4). Every five minutes a node's poll client sends a poll request over mutual TLS with its current addresses, the directives it has finished reporting, and its free slots. The orchestrator replies with queued directives. Directives are acknowledged only after their report is submitted. A directive with no report by its deadline is escalated, so a failure is never silent. Polling also works behind NAT and on intermittent links, and remote nodes reach an orchestrator with only an internal address through a TCP pass-through proxy, so TLS stays end to end.

\paragraph{The bounded loop} Each directive runs as one process. The model is offered a closed set of typed, read-only collection tools: thirteen on Linux, ten on macOS and thirteen on Windows, covering processes, connections, logons, persistence, event logs and file metadata. It is never offered a shell: tool arguments are type-checked, and programs run with fixed arguments. A result too long for the prompt is cut, and the model is told to narrow its filters. The citation check of Section~\ref{sec:pipeline} applies here too, and the loop is bounded in steps (default 8), tool calls (24), time per call (60\,s) and total time (25\,min). The directive and all tool results are delimited and treated as untrusted data, never instructions. The objective set by the orchestrator is the only trusted text. The prompts and control tools come from one shared specification file used by both runtimes.

\paragraph{Runtimes and privilege} Investigation must read what an attacker may have touched, so the loop runs as root or SYSTEM. On Linux, a hardened service unit restricts it to the capabilities needed to read files and other processes' state, blocks debugging system calls, and makes the file system read-only except for the spool. Windows nodes run entirely on the PowerShell that ships with Windows, so no additional runtime needs patching. Linux and macOS nodes use a root-owned Node.js from its official sources. The installers refuse a runtime that a non-administrator could modify.

\paragraph{Model access} Each node calls its model endpoint directly, whether local or hosted, and nodes can use different models. A node that uses a hosted model holds a provider key, readable only by root or SYSTEM.

\paragraph{Findings return to the case} The report sink accepts a report only over a connection with a fleet certificate and with a bearer token, stores it, and, when the directive came from a case, posts the finding to that case as a comment under a dedicated service account. That account is excluded from analyst decisions, so a node's finding can inform the analyst but never masquerades as one. On the test cluster, a case opened on an analyst's request was dispatched to a Windows node, and the node's finding was posted to the case.

\subsection{Enrollment}
\label{sec:enroll}

A node installer asks for two things: the orchestrator's address and an enrollment secret (R5). The secret authenticates both ends without being transmitted. In a \emph{hello} exchange, the node sends a random nonce over TLS without verifying the server. The server returns the fleet's certificate authority and an HMAC-SHA256 proof, keyed by the secret, over both nonces, the CA certificate and the server's own TLS certificate. The node verifies the proof against the certificate it actually observed. It then checks that the observed certificate is issued by the received CA and names the address it dialed. Only then does it trust the CA. It submits a locally generated certificate request and a locally generated remediation key, together with its own HMAC proof, over a connection verified against that CA. Nonces are single-use and expire after five minutes. The server issues a client certificate naming only the enrolled host, never an address it observed (behind NAT or a proxy that is the gateway's), records the node's machine identifier, returns the report token and the model defaults, and stores the remediation key through a root-owned importer that the network-facing service cannot bypass. 

\paragraph{Why the exchange resists common attacks} We give an informal argument, not a proof, assuming that HMAC-SHA256 is unforgeable without the secret. \emph{Impersonating the orchestrator} requires a server proof over the node's fresh nonce, so an old reply cannot be replayed. \emph{Relaying} fails because the proof covers the certificate the node observed: a relay that terminates TLS presents its own. \emph{Reflection} fails because the two proofs cover different labels. \emph{Substituting the node's request} fails because the client proof covers hashes of the certificate request and of the remediation key. \emph{Offline guessing} remains possible for anyone who obtains a proof, since the other inputs are visible to them. The secret must therefore have high entropy. The installer generates 256 random bits, and the server refuses secrets shorter than 32 characters. The exchange authenticates possession of a fleet-wide secret, not a particular host (Section~\ref{sec:discussion}).

\subsection{Gated Remediation}
\label{sec:remediation}

\begin{figure*}[t]
  \centering
  \includegraphics[width=0.78\textwidth]{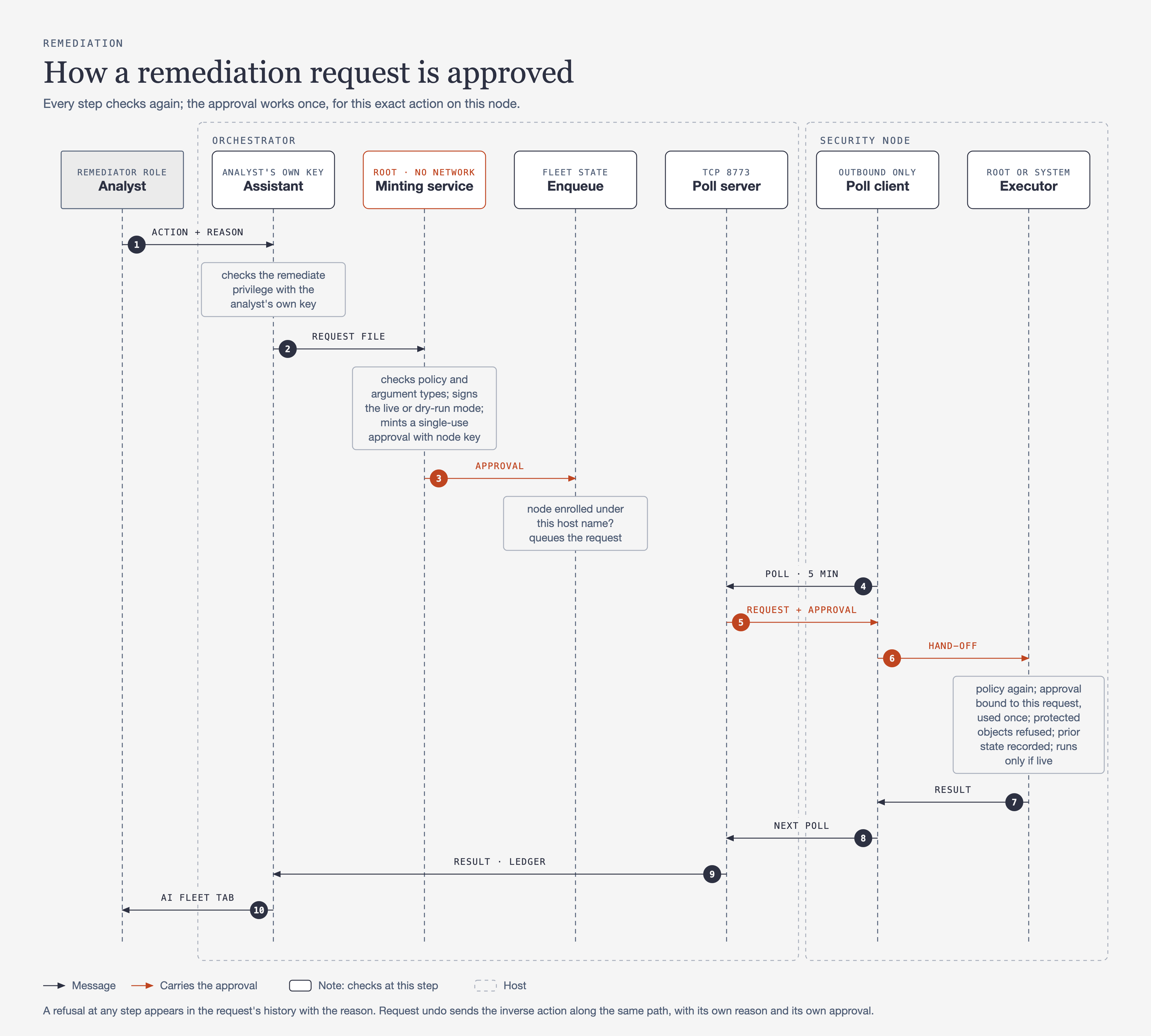}
  \caption{How a remediation request is approved. The analyst's request passes the assistant (1), a root minting service with no network access (2) that issues a single-use approval bound to this action and node (3), and the fleet queue. The node fetches it on its next poll (4, 5) and hands it to a local executor (6), which checks it again and refuses protected objects. The result returns on the next poll (7--10). No step involves a model.}
  \label{fig:remediation}
\end{figure*}

Investigating agents have no tool that changes a host and no path to the service that does. Remediation starts with a person (Figure~\ref{fig:remediation}).

\paragraph{Catalog} The node policy defines 16 kinds of host action as typed intents: containing the host, blocking an address or a domain, stopping a process, disabling a service, quarantining a file, disabling a local account, ending sessions, removing administrator rights, requiring a password change, revoking an SSH key, disabling scheduled tasks and other autostart entries, and restoring a security agent or the audit policy. Each node offers the actions its operating system supports. Actions apply to the host only. Directory services, identity providers and cloud accounts are out of scope.

\paragraph{Request and approval} An analyst who holds a dedicated SIEM role requests an action in the web assistant, with a reason, after seeing the commands it will run. The assistant checks the role with the analyst's own key. A separate root service with no network access checks the request against the policy, signs into it whether the fleet is live or in dry-run, and mints an approval: an HMAC over exactly this request, with that node's key. The node receives both on its next poll. Its executor, a separate service, checks the policy again, verifies and consumes the approval so that it cannot be replayed, and runs a fixed command with no shell. Everything is recorded in the ledger.

\paragraph{Limits on a valid approval} The executor refuses to act on protected objects whatever the approval says: built-in accounts and the last enabled administrator, the fleet's and the SIEM agent's own services, remote administration, system directories, and the addresses the host needs to stay reachable. Stopping a process requires its start time, so a reused process identifier is refused. New installations are dry-run: the executor reports what it would do until an administrator turns the fleet live, and a host can be pinned to dry-run locally.

\paragraph{Undo and containment} Before a change, the executor records the prior state and copies what it edits, and nothing is deleted. Undo is another request, with its own reason and approval, that restores what was recorded. Stopping a process, ending sessions and restoring a security agent cannot be undone, and the assistant says so. A contained host reaches only the orchestrator, an allowlist that keeps its telemetry flowing, its model endpoint, DNS and DHCP. If it never reaches the orchestrator within ten minutes of containment, it releases itself, so that a wrong allowlist cannot cut it off for good.

Remediation can also be left out entirely, for a read-only fleet.

\section{Keeping Analysts in Charge}
\label{sec:assistant}

The web assistant runs on the orchestrator and is reachable only from the analyst network. Analysts sign in with their own SIEM accounts and, by default, a one-time code from an authenticator app. The assistant obtains a short-lived key on their behalf, so every query runs with that analyst's permissions, and no password is stored. It shows cases, investigations, triage and node reports, fleet state and the agents' memory. Chat answers questions in plain language using the investigator's own read-only query tools under the analyst's key, citing the query behind each statement. This gives teams on the free license a capability that the SIEM vendor offers only with a paid subscription. Analysts whose role allows them to close alerts can also act: add standing notes, comment on or close cases, send directives to nodes, investigate a specific triage report on demand, open a case from a node report, have the investigator open a case for an investigation that opened none, or, with the remediation role, request a remediation (Section~\ref{sec:remediation}). A case opened this way is opened under the investigator's own account, because the dispatcher sends nodes only the cases the investigator opened. A case an analyst opens is never dispatched, so the right to create a case does not carry the right to task a node. Every action shows a preview of exactly what will be sent and is recorded under the analyst's name.

\section{Deployment and Evaluation}
\label{sec:eval}

The evaluation is a pilot that describes how the system behaved in operation. It does not measure the accuracy of the verdicts or test the security controls systematically. Both remain future work (Section~\ref{sec:discussion}).

\subsection{Pilot Operation}
\label{sec:pilot}

\paragraph{Deployment} We report a pilot in one academic SOC, not a commercial one, on two deployments of the Elastic Stack~8.19 on the free Basic license, each with Elastic Defend on endpoints and a network intrusion detection sensor. Deployment~A is the academic SOC's lab: its orchestrator runs the investigator, the assistant and fleet dispatch, and enrolled nodes run Ubuntu, Windows and macOS. Deployment~B monitors research and service hosts and runs the investigator and the assistant without nodes. Over December 2--17, 2026, the pipeline wrote 1{,}545 triage reports on 31 host names or addresses and 176 investigations in A, and 1{,}587 triage reports on 46 names or addresses and 409 investigations in B (from December 6). It opened 33 cases in A and 29 in B. The pilot used four hosted models: Google's Gemini 4 Carbon and Gemini 4 Hydrogen, OpenAI's GPT-6 Luna and Anthropic's Claude Haiku 5.5 (Carbon, Hydrogen, Luna and Haiku below). All were reached through Carnegie Mellon University's AI gateway, whose contracts with the providers exclude the use of submitted data to train public models~\cite{cmugateway}. These numbers describe behavior, not accuracy: the system was upgraded and reconfigured throughout the period, so they reflect the series of releases that led to v0.3.3.

\paragraph{Triage} Triage closed 4{,}528 alerts in A and 36{,}507 in B, each with a written verdict (Table~\ref{tab:triage}). The totals say little about the model: 79\% of B's closures date from its first two days or so, under Luna, which left 72\% of its reports inconclusive. In addition, 20 of its 340 reports, each covering many repetitive alerts, account for 83\% of the alerts it closed. The deployment mattered at least as much as the model. Hydrogen judged 87\% of triage reports benign in A but 42\% in B, and Haiku left 9\% inconclusive in A and 71\% in B in overlapping periods. B has more machine-learning anomaly alerts, hosts without an endpoint agent and fewer analyst notes. Its inconclusive reports were also concentrated: from December 13, eight hosts produced 89\% of them.

In A, Haiku ran twice. It left 28\% of reports inconclusive in the first period and 9\% in the second, after analysts had written notes, which applied to 54\% of the later reports, and after several fixes to the system. This is consistent with context mattering as much as the choice of model, but the comparison is not controlled: the lab was also quieter in the second period.

\begin{table}[t]
  \centering
  \caption{Triage during the pilot, by deployment and model in order of use. Percentages are of reports with a verdict, and ``notes'' is the share of reports that record an analyst note.}
  \label{tab:triage}
  \setlength{\tabcolsep}{3.2pt}
  \footnotesize
  \begin{tabular}{llrrrrr}
    \toprule
    Dep. & Model & Reports & Benign & Inconcl. & Notes & Closed \\
         &       &         & or FP  &          &       & alerts \\
    \midrule
    A & Haiku 5.5 (first)  & 511 & 67\% & 28\% & 1\%  & 1{,}441 \\
    A & Hydrogen           & 701 & 87\% & 9\%  & 52\% & 1{,}852 \\
    A & Haiku 5.5 (second) & 333 & 90\% & 9\%  & 54\% & 1{,}235 \\
    \midrule
    B & GPT-6 Luna         & 340 & 28\% & 72\% & 1\%  & 28{,}956 \\
    B & Carbon             & 32  & 3\%  & 97\% & 0\%  & 15 \\
    B & Hydrogen           & 215 & 42\% & 58\% & 24\% & 469 \\
    B & Haiku 5.5          & 1{,}000 & 28\% & 71\% & 20\% & 7{,}067 \\
    \bottomrule
  \end{tabular}
\end{table}

\paragraph{Investigations by model} Table~\ref{tab:models} compares the models on investigations. The closest to a like-for-like comparison comes from the 22 hosts in B that both GPT and Gemini models investigated, because open cases were re-investigated as the model changed: Luna left 61 of 82 investigations inconclusive (74\%), the Gemini models 6 of 62 (10\%). On the same hosts, Haiku left 135 of 236 inconclusive (57\%). An investigation is not shown the case's earlier AI reports, so a later model does not inherit an earlier verdict, but the hosts' activity and the analyst notes did change between models. Luna also worked longer, with a median of 12 steps and 53 queries against 5.5--7 and 24--29 for the Gemini models in B. Median token use per investigation ranged only from 207{,}000 to 298{,}000, partly because each run has a budget of 300{,}000, so the price per token largely determines the bill.

A low inconclusive rate is not evidence of accuracy: a model can be confidently wrong. The operators judged Carbon's verdicts the most reliable but its price the highest, left Luna because of the reports it returned to them, and settled on Haiku in B on price. We treat these as the operators' judgments. A fair comparison needs identical, labeled inputs, which we leave to future work (Section~\ref{sec:discussion}).

\begin{table*}[t]
  \centering
  \caption{Investigations during the pilot, by deployment and model in order of use. Percentages are of investigations with a verdict (first numeric column). Steps, queries, tokens and time are medians. Eight further investigations, which stopped because an analyst had closed the case, count only toward the medians. Periods and workloads differ between rows (see the text).}
  \label{tab:models}
  \setlength{\tabcolsep}{3.5pt}
  \footnotesize
  \begin{tabular}{llrrrrrrrrr}
    \toprule
    Dep. & Model & With verdict & Inconclusive & Benign or FP & Malicious$^{*}$ & High confidence & Steps & Queries & Tokens & Time (s) \\
    \midrule
    A & Claude Haiku 5.5 (Dec 2--7)   & 88  & 70\% & 12.5\% & 17\% & 0\%  & 8   & 21 & 267k & 68 \\
    A & Gemini 4 Hydrogen (Dec 8--13) & 62  & 19\% & 44\% & 37\% & 42\% & 5   & 22 & 231k & 104 \\
    A & Claude Haiku 5.5 (Dec 14--16) & 24  & 58\% & 12.5\% & 29\% & 0\%  & 7   & 21 & 269k & 65 \\
    \midrule
    B & GPT-6 Luna (Dec 6--8)         & 86  & 76\% & 24\% & 0\%  & 16\% & 12  & 53 & 298k & 207 \\
    B & Gemini 4 Carbon (Dec 8)       & 8   & 12.5\% & 87.5\% & 0\%  & 87.5\% & 5.5 & 24 & 207k & 248 \\
    B & Gemini 4 Hydrogen (Dec 8--10) & 55  & 9\%  & 91\% & 0\%  & 84\% & 7   & 29 & 253k & 134 \\
    B & Claude Haiku 5.5 (Dec 10--17) & 254 & 58\% & 38\% & 4\%  & 0\%  & 8   & 23 & 272k & 85 \\
    \bottomrule
    \multicolumn{11}{l}{\footnotesize $^{*}$Likely or confirmed malicious. In A, these are largely authorized penetration tests and scans, not intrusions (see the text).}
  \end{tabular}
\end{table*}

\paragraph{Penetration tests} Three authorized engagements ran in A during the pilot. We describe the second in detail. On December 9, the pentest agent (Section~\ref{sec:overview}) ran an engagement against four hosts in A, two Linux and two Windows, under a written scope: all TCP and the top 100 UDP ports, vulnerability scanning with and without credentials, and authorized exploitation that stops after demonstration. It scanned all four hosts, logged in to both Linux hosts with supplied credentials, obtained root through unrestricted sudo rights on both, read the password-hash file on one, and ran data-exposure scripts. Hydrogen was the only model running on the orchestrator, while the two Linux nodes used Haiku and Luna. An analyst note named the tester's address as the pentest agent but did not list targets or permitted actions. On the Windows hosts, which saw only probes, investigations traced the probes to the pentest agent, found no follow-on activity and called them benign. Triage left the scanner's exploit-signature alerts inconclusive. Both Linux hosts received cases with a medium severity: one opened from the scanner's credentialed logins before the privilege escalation, the other after it, and later reports named the password-file read and the data-exposure scripts. The reports attributed the activity to the pentest agent but asked an analyst to confirm, because the note did not authorize logins or reading credentials. No report called the root access benign. The security nodes on both Linux hosts, dispatched by these cases, judged the activity suspicious in their first reports. One of them escalated it and, in its next report, named the exact privileged commands at the minute the engagement log records them. Two errors stand out: the reports described the scanner's failed logins with invalid user names as brute force, though the scope prohibited password guessing and none took place, and one Windows host was called benign with high confidence and its alerts closed, on a note that did not authorize scanning. The first investigation after the escalation reached the case 36 minutes later on one host and 1 hour 42 minutes later on the other, where a case was already open. There, triage had reported the new activity after 32 minutes, but the next investigation ran an hour after that. A third engagement, on December 14, again led to a case judged likely malicious, which the analyst closed as authorized.

\paragraph{Node investigations} In A, nodes on five hosts posted 57 findings to 11 cases, 47 of them with Haiku and 10 with Luna. The median run took 8 steps, the default limit, on every operating system. It used 23 queries, about 113{,}000 tokens and 60 seconds on Linux (22 runs on two hosts), 23 queries, 127{,}000 tokens and 75 seconds on macOS (22 runs on one host), and 21 queries, 124{,}000 tokens and 73 seconds on Windows (13 runs on two hosts). That is roughly half the tokens of a median investigation by the orchestrator (Table~\ref{tab:models}).

\paragraph{Analyst agreement} Analysts closed 20 of the 62 cases, but recorded a disposition on only four, so the pilot cannot say how often they agreed with the AI. We consider this its main gap.

\section{Operational Findings}
\label{sec:findings}

We report findings from bringing the system into operation, which we believe apply to agentic security deployments generally.

\paragraph{Agents flag authorized change they cannot see} The investigation agent judged the installation of the fleet's own node components on a monitored host \emph{likely malicious}: administrator logins, privilege escalation and new root-owned services formed, to the model, a plausible attack chain. The node's own investigation likewise flagged its fleet services as unexplained persistence. Both judgments are correct given the evidence available. The missing input is the change record. Analyst notes can supply it, but only if operators write them before planned work. Agentic triage turns change management from a compliance exercise into an input the detection pipeline depends on. For the SOC's own software we added the deployment context (Section~\ref{sec:pipeline}). It removed those false alarms but exposed the next gap: a node still read the administrator's logons just before enrollment as unrelated to the install, and Windows' own behavior during installation (on-the-fly compilation of helper code, automatic root certificate updates) looked suspicious until the self-description named it. After an upgrade, a node again flagged its own rewritten code and services as unexplained root changes, because the context gave only the enrollment time. It now records every install and upgrade. A self-description must track what the installers actually cause, including the operating system's side effects, and when.

\paragraph{Thresholds and feedback silently suppress work} Analysts observed malicious triage reports that were never investigated. The cause was a confidence threshold that admitted only high-confidence malicious verdicts. Later, an inconclusive investigation of network scanning against a host opened no case, because an analyst had closed an unrelated case on the same host days before, and the feedback rule held back cases for the whole host. In both cases the system behaved as configured, but nothing on the report explained why work stopped. Agentic pipelines need to surface their own selection decisions, not only their results, and analyst feedback must be scoped to the activity the analyst judged, not to the host. Per-host cooldowns and a per-run cap later left high-confidence malicious reports uninvestigated when they arrived behind routine ones. Replacing first-come selection with the priority queue of Section~\ref{sec:pipeline} removed that loss, and the assistant now shows each triage report's reason for not being investigated.

\paragraph{A slow lookup can stop the pipeline} A retry lookup issued without a time bound scanned all alert data, exceeded the request timeout, and aborted every hourly run, so the checkpoint never advanced and alerts aged out of the analysis window. The fix was to bound the lookup to the analysis window and to treat its failure as non-fatal. In agentic pipelines, robustness of the non-AI plumbing determines whether the AI ever runs.

\paragraph{Labels leak across stages} Integration alert names are recorded with a product prefix in reports. Matching operator noise patterns against the prefixed text caused one stage to discard alerts the other stage had kept. Consistent data contracts between agent stages matter as much as the prompts.

\paragraph{Evidence checks can discard evidence} When the model wrote prose in a citation field (``Q3: logons from \ldots'') instead of bare identifiers, the node's citation check did not recognize the identifier and removed valid citations, leaving indicators with no evidence. A verifier stricter than the model's formatting fails silently in the conservative direction. It must extract what it checks rather than demand an exact form.

\paragraph{Controls can look applied} On one orchestrator, the installer's firewall rules for the fleet ports were saved but not enforced, because the host firewall was off, and the installer's own check reported success. Mutual TLS and the enrollment secret still protected the ports, but a layer the documentation promised was missing. Installers must verify the effect of a control, not the exit status of the command that configures it.

\paragraph{Inconclusive is not free} An inconclusive investigation is the agent's way of handing a case to a human, and it is often the right answer. But each one costs analyst time, and the number of them depends heavily on the model (Section~\ref{sec:pilot}). Confidence did not help analysts decide what to read first: in A, Haiku gave medium confidence to every investigation. Choosing a model for an agentic SOC is choosing how much work reaches the analysts, and that cost belongs in the comparison alongside token price.

\paragraph{Authorization must be specific} During the first penetration test, the agents correctly detected the activity and called it likely malicious, and every resulting case was a false alarm to the analysts, because no note recorded the engagement. During the second, the incomplete note described in Section~\ref{sec:pilot} produced both the behavior we want, a request for confirmation, and one we do not, a closure that read more into the note than it said. Notes that authorize testing need the source, the targets, the window and the permitted actions. Scope matters as much as text: a note describing an external scanner was scoped to the monitored hosts' own address ranges, matched no host, and left an authorized scan to be escalated repeatedly. Notes now have a separate scope for outside addresses, and one proposed from a case must match that case.

\paragraph{Follow-on agents need the latest context} The dispatcher first sent a node the case's description, which is the first AI report, even after later investigations had replaced it. A node then spent its run checking claims that the newest report had already withdrawn. Agents that act on a case must receive its current state, not its opening.

\paragraph{Structured output drifts} Once in the first 87 investigation reports in A, a model returned its recommended actions as one string instead of a list, and the report listed single characters as actions. Every list field a model fills must be validated as a list, with a string accepted as one entry or split into lines. More seriously, some reports recorded \emph{likely malicious} in the verdict field while their written conclusion said inconclusive, leaning benign. Software acts on the field and analysts read the text, which is why the two are now compared (Section~\ref{sec:pipeline}).

\paragraph{Words collide across products} Reports used ``fleet'' both for our security nodes and for the SIEM vendor's agent-management product, and an analyst could not always tell which was meant. Models are now told to write ``AI Fleet'' for the nodes and ``Elastic Fleet'' for the vendor's product. A query tool whose name used ``fleet'' to mean all monitored hosts led models to write ``fleet sweep'' until we renamed it. Names in prompts and tool descriptions become the vocabulary of the reports.

\paragraph{Tool errors are common but shallow} In B, 59\% of investigations with a verdict had at least one failed query, although only 3\% of all queries failed. In A, the figures were 25\% and 2\%. The most frequent causes were a host name passed where a process identifier was needed, fields the tool does not offer, and queries that timed out. A failed query cannot support a statement, but it spends part of a bounded budget. Error messages written for the model, which say what to pass instead, belong in a tool's interface as much as its parameters do.

\paragraph{Bound what reaches the model} Seven triage runs in A failed with a model error, most of them after sending 400{,}000--580{,}000 tokens in two calls, against a median near 20{,}000 per report. A host under a flood of events is the one that most needs triage, and it was the one whose prompt was too large to answer. Input must be summarized to a limit before the call, which the next release does (Section~\ref{sec:discussion}).

\paragraph{An alert can exist twice} Many alerts that the AI judged benign stayed open. The SIEM copies an integration's alert into its own alert index through a rule, and the rule's exceptions, set by the operators to reduce noise, prevented the copy that triage would have closed. Whatever the verdict, there was nothing to close. Reports now count the copies found and warn when there are none. An agent's effect should be measured in the system of record, not inferred from its verdict.

\section{Discussion and Limitations}
\label{sec:discussion}

\paragraph{Generality} The system was designed for small teams protecting Digital Public Infrastructure, but its pattern is not specific to that setting or to security. The pattern has three parts: a bounded agent working through typed read-only tools, reports that cite evidence, and every change to a host gated by a single-use human approval. The same pattern could serve other operations in which evidence is spread over many machines and a wrong action is costly, such as reliability engineering or compliance review. What must be rebuilt for each domain is the tool set and the policy. The loop, the citation check, the routing by machine identity and the approval path are independent of security. We have not tested the pattern outside security.

\paragraph{Automatic closure} One consequential state change is not gated by a person: triage closes alerts it judges benign or false positive. We accept this because the action is reversible, labeled and visible, and because a queue nobody reads protects no one. It is also where an error is most likely to go unseen, and we have not measured how often a closure is wrong. Until that is known, analysts should review a sample of closed alerts.

\paragraph{Limitations} \emph{Accuracy.} We have not measured how often triage closes an alert it should have left open, or what share of an attacker's changes a node finds. \emph{Models.} Verdicts and the inconclusive rate depend strongly on the model (Table~\ref{tab:models}), and the prompts were developed mainly with Claude and GPT models. We have not measured sensitivity to prompt wording, and the pilot used only hosted models, so it says nothing about the local default. \emph{Prompt injection.} Alert fields, logs and file contents are controlled by whoever generates them. Delimiting them as data reduces the risk but does not remove it. The absence of write tools limits what an injected instruction can do to a host, but not its effect on a verdict: an attacker who persuades triage that an alert is benign gets it closed. \emph{Node visibility.} A node does not see everything on its host. On Linux, its service has a private view of the temporary folders, so files that an attacker leaves there are missed. On Windows, the persistence tool omits Run keys that start a program signed by Microsoft, such as PowerShell, unless the model asks for them. On Linux and macOS, a line in a shell start-up file is shown only if it matches a known pattern. A clean report is therefore not proof of a clean host. \emph{Trust.} The release does not fully verify what an enrolled node submits, so a compromised node could send false findings, and a report should be trusted no more than the least trusted node in the fleet. The enrollment secret admits any host name to whoever holds it. Revoking a single node's certificate is not implemented. Removing a node from the fleet state stops it from polling, but its certificate stays valid until it expires, and any provider key it holds must be revoked at the provider. The minting service relies on the assistant having checked the analyst's role, so an attacker who controls the assistant's service account could request any action in the policy. Single-use approvals, protected objects, hosts pinned to dry-run and the ledger limit the damage but do not prevent it. \emph{Routing} assumes that the SIEM agent and the node report the same machine identifier. \emph{Context.} The deployment context states what the fleet installs, not whether the administrator who installed it was authorized. \emph{Coverage.} macOS nodes were tested on Intel hardware only, and we have not evaluated remediation under a real incident. \emph{Scale.} Triage is sequential, one investigation runs at a time, and a single poll server backed by an embedded database serves the fleet. This suits tens of hosts, but we have not tested it with thousands.

\paragraph{Future work} The pilot led to changes that are implemented for the next release, v0.3.4, and that we have not yet evaluated. Triage summarizes a host's events when they would exceed a token limit, and a node summarizes a long result instead of cutting it. Each investigation starts from a first round of queries fixed in code, and tool errors tell the model what to pass instead. Nodes can call the model through a relay on the orchestrator, so that no node holds a provider key. An optional setting replaces internal addresses, internal host names and user names with tokens before a call to a hosted model. Prompts put their stable part first, so that providers can cache it and bill it at a lower price. We plan to measure how these changes affect cost, failed queries and verdicts.

The first measurements we plan concern accuracy. Two analysts who did not build the system will independently label 100 of the pilot's closing decisions, 50 from each deployment, without seeing the AI's explanation or the model. On Linux, macOS and Windows, we will plant harmless persistence items under ordinary names and count those a node finds, those it flags, and what it flags on an unchanged host. We will also test the security controls systematically, with attempts to misuse enrollment, polling, reporting and remediation approvals, and with prompt injection through alert fields, case text and host files. Stronger checks on node reports are planned as well.

We also plan to compare models by replay. A replay mode, part of the release, reruns past triage reports without changing anything: every model receives the same reports, the same frozen notes and a clock fixed at the report's time. On a set whose labels come from penetration-test logs, planted artifacts and analysts, this measures accuracy and missed attacks. Further steps are a longer measurement window with a frozen configuration, and tests with a local model.

\paragraph{Threats to validity} The pilot numbers come from two deployments in a single academic SOC, operated by the authors' team, and some of the analysts who closed cases also built the system. A commercial SOC may differ in workload, staffing and obligations to customers, so our results may not carry over to one. Models ran in different periods on different workloads while notes accumulated and the software changed, which is why Section~\ref{sec:pilot} draws no conclusion about accuracy. Known malicious activity comes from authorized penetration tests on a few lab hosts, run by an AI agent whose techniques differ from those of a human adversary. Analysts confirmed no intrusion during the pilot, so we cannot say how the system performs against one. Hosted models can change under the same name, so we record the model identifier and the dates. Differences between the two deployments cannot be attributed to a single cause.

\section{Conclusion}
\label{sec:conclusion}

We presented an open-source agentic SOC for teams with few analysts and a free SIEM license. It triages alerts by host, investigates with typed read-only tools, carries open questions to the host through nodes that accept no inbound connections, and leaves every change to a host to a person, through an approval that works once and for one action.

The pilot, run in an academic SOC, suggests three lessons beyond this system. First, the cost of an agentic SOC is measured in the work it returns to analysts, and that differs more between models than token use does. Second, context decides much of the outcome: missing authorization notes, missing knowledge of the SOC's own components and gaps in telemetry each led to needless escalation or inconclusive reports, whatever the model. Third, many failures were not failures of the model but of the software around it: a threshold, a feedback rule, an unbounded lookup, a missing copy of an alert. They were silent: nothing in a verdict revealed them. An agentic pipeline has to record what it did not do, and why.

The pilot does not establish how accurate the verdicts are, and measuring that, along with systematic security testing, comes next. The code, including the replay mode, is available so that other teams can measure accuracy on their own alerts.

\section*{Disclosure of Generative AI Use}
Anthropic's Claude models (Opus and Sonnet) were used to implement and revise the system, to draft and revise this manuscript, and to write and run the scripts that computed the pilot statistics from the system's exported records. The authors take responsibility for the content of the paper.

\section*{Acknowledgment}
The authors thank the Upanzi Network and CyLab-Africa teams, and the CMU-Africa students who tested the system, for infrastructure access, operational support and feedback. This research is part of the Upanzi Network initiative, funded by the Gates Foundation under Investment ID INV-032036.


\begin{thebibliography}{99}

\bibitem{alahmadi2022}
B.~A. Alahmadi, L.~Axon, and I.~Martinovic, ``99\% false positives: A qualitative study of SOC analysts' perspectives on security alarms,'' in \emph{Proc. 31st USENIX Security Symp.}, 2022, pp.~2783--2800.

\bibitem{tshekiso2025}
O.~Tshekiso, L.~Chacha, A.~Gueye, and H.~Hibshi, ``Scaling cybersecurity education in Africa: Insights from a capacity-building initiative,'' in \emph{Proc. ACM Global Computing Education Conf. (CompEd)}, vol.~1, 2025, pp.~261--267, doi: 10.1145/3736181.3747155.

\bibitem{agentsoc}
J.~Roy and S.~K. Singh, ``AgentSOC: A multi-layer agentic AI framework for security operations automation,'' in \emph{Proc. IEEE 5th Int. Conf. AI in Cybersecurity (ICAIC)}, 2026, arXiv:2604.20134.

\bibitem{cortex}
B.~Wei \emph{et~al.}, ``CORTEX: Collaborative LLM agents for high-stakes alert triage,'' arXiv:2510.00311, 2025.

\bibitem{policyhunt}
R.~Sahay \emph{et~al.}, ``Policy-guided threat hunting: An LLM enabled framework with Splunk SOC triage,'' arXiv:2603.23966, 2026.

\bibitem{vinay2025}
V.~Vinay, ``The evolution of agentic AI in cybersecurity: From single LLM reasoners to multi-agent systems and autonomous pipelines,'' in \emph{Proc. IEEE 5th Int. Conf. AI in Cybersecurity (ICAIC)}, 2026, pp.~1--8, doi: 10.1109/ICAIC67076.2026.11395809, arXiv:2512.06659.

\bibitem{lazer2026}
S.~J. Lazer, K.~Aryal, M.~Gupta, and E.~Bertino, ``A survey of agentic AI and cybersecurity: Challenges, opportunities and use-case prototypes,'' arXiv:2601.05293, 2026.

\bibitem{sia}
S.~Jajodia, M.~Sultana, S.~Majumdar, A.~Taylor, and G.~Vandenberghe, ``Before you hand over the wheel: Evaluating LLMs for security incident analysis,'' arXiv:2603.06422, 2026.

\bibitem{cybersoceval}
L.~Deason \emph{et~al.}, ``CyberSOCEval: Benchmarking LLMs capabilities for malware analysis and threat intelligence reasoning,'' arXiv:2509.20166, 2025.

\bibitem{singh2025}
R.~Singh \emph{et~al.}, ``LLMs in the SOC: An empirical study of human-AI collaboration in security operations centres,'' in \emph{Proc. IEEE Symp. Security and Privacy (SP)}, 2026, pp.~4262--4281, doi: 10.1109/SP63933.2026.00111, arXiv:2508.18947.

\bibitem{governed}
Q.~Jing, ``Separation of duties for privileged LLM agents: A governed execution architecture with measured security-utility trade-offs,'' arXiv:2609.38224, 2026.

\bibitem{toolpoison}
F.~Shaikh and B.~Montaruli, ``MCP tool poisoning in agentic AI frameworks: A cross-framework measurement study,'' in \emph{Proc. 19th ACM Workshop on Artificial Intelligence and Security (AISec)}, 2026, pp.~281--292, doi: 10.1145/3847352.3848107, arXiv:2611.03555.

\bibitem{google2025}
P.~Chakravarty and V.~Ganti, ``The dawn of agentic AI in security operations at RSAC 2025,'' Google Cloud Blog, Apr.~28, 2025. \url{https://cloud.google.com/blog/products/identity-security/the-dawn-of-agentic-ai-in-security-operations-at-rsac-2025}

\bibitem{omdia2025}
Omdia, ``Market landscape: Agentic security operations center (SOC), 2025.'' \url{https://omdia.tech.informa.com/om139309/market-landscape-agentic-security-operations-center-soc--2025}

\bibitem{cmugateway}
Carnegie Mellon University Computing Services, ``AI Gateway.'' \url{https://www.cmu.edu/computing/services/ai/tools/ai-gateway/index.html}

\end{thebibliography}
\end{document}